\RequirePackage{fix-cm}
\documentclass[conference,a4paper]{IEEEtran}
\IEEEoverridecommandlockouts
\usepackage{amsmath,amssymb}
\usepackage{graphicx}
\usepackage{tikz}
\usepackage[hidelinks]{hyperref}
\hypersetup{pdftitle={Building Neural Networks into the Physical Signal Path: Error Tolerance, Node Efficiency, and Injection Programming}, pdfauthor={Teng Wang, Songyuan Li, Xiangwei Zhu}}
\title{Building Neural Networks into the Physical Signal Path: Error Tolerance, Node Efficiency, and Injection Programming\thanks{The paper was supported by the National Natural Science Foundation of China under Grant Nos. T2350005 and T2541041.}}
\author{\IEEEauthorblockN{Teng Wang\textsuperscript{1,*}, Songyuan Li\textsuperscript{2,*}, and Xiangwei Zhu\textsuperscript{1}}
\IEEEauthorblockA{\textsuperscript{1}School of Electronics and Communication Engineering, Sun Yat-sen University, Shenzhen 518107, China\\
\textsuperscript{2}Faculty of Computility Microelectronics, Shenzhen University of Advanced Technology, Shenzhen, China\\
\footnotesize \href{mailto:wangt556@mail.sysu.edu.cn}{wangt556@mail.sysu.edu.cn}\quad \href{mailto:lisongyuan@suat-sz.edu.cn}{lisongyuan@suat-sz.edu.cn}\quad \href{mailto:zhuxw666@mail.sysu.edu.cn}{zhuxw666@mail.sysu.edu.cn}\\
\textsuperscript{*}Teng Wang and Songyuan Li contributed equally to this work.}}
\begin{document}
\maketitle

\begin{abstract}
A design choice shared by many hardware neural networks, including physical neural networks and analogue neuromorphic circuits, is how to organize the transformations a signal undergoes during inference. We distinguish two arrangements. In situ computing extracts features from a medium's collective response. In-journey computing connects physical elements so that a propagating signal undergoes the successive operations of a specified network. We examine three requirements for analogue in-memory inference along this path. Under static multiplicative weight errors with a relative standard deviation of 10\%, 13 of 19 pretrained ImageNet classifiers with task-specific heads retained at least 90\% of their clean accuracy in all 100 draws. Six networks with three tunnel-diode basis functions retained 94.32--97.79\% of their clean accuracies at 31\% coefficient error on MNIST and FashionMNIST. On FashionMNIST, a three-basis network achieved 88.65\% accuracy with 134,980 logical edges, compared with 88.48\% and 434,816 edges for a tunnel-diode multilayer perceptron. Floating-gate arrays demonstrate post-fabrication weight updates, and ionic devices retain changes in branch gain. Cold-metal transport simulations supply candidate nonlinear responses whose post-fabrication control remains unverified. These results tie the required precision to the trained model, the attainable connectivity to the choice of nonlinear basis, and the programming mechanism to the response parameter that must change.

\end{abstract}


\begin{figure*}[t]
\centering
\input{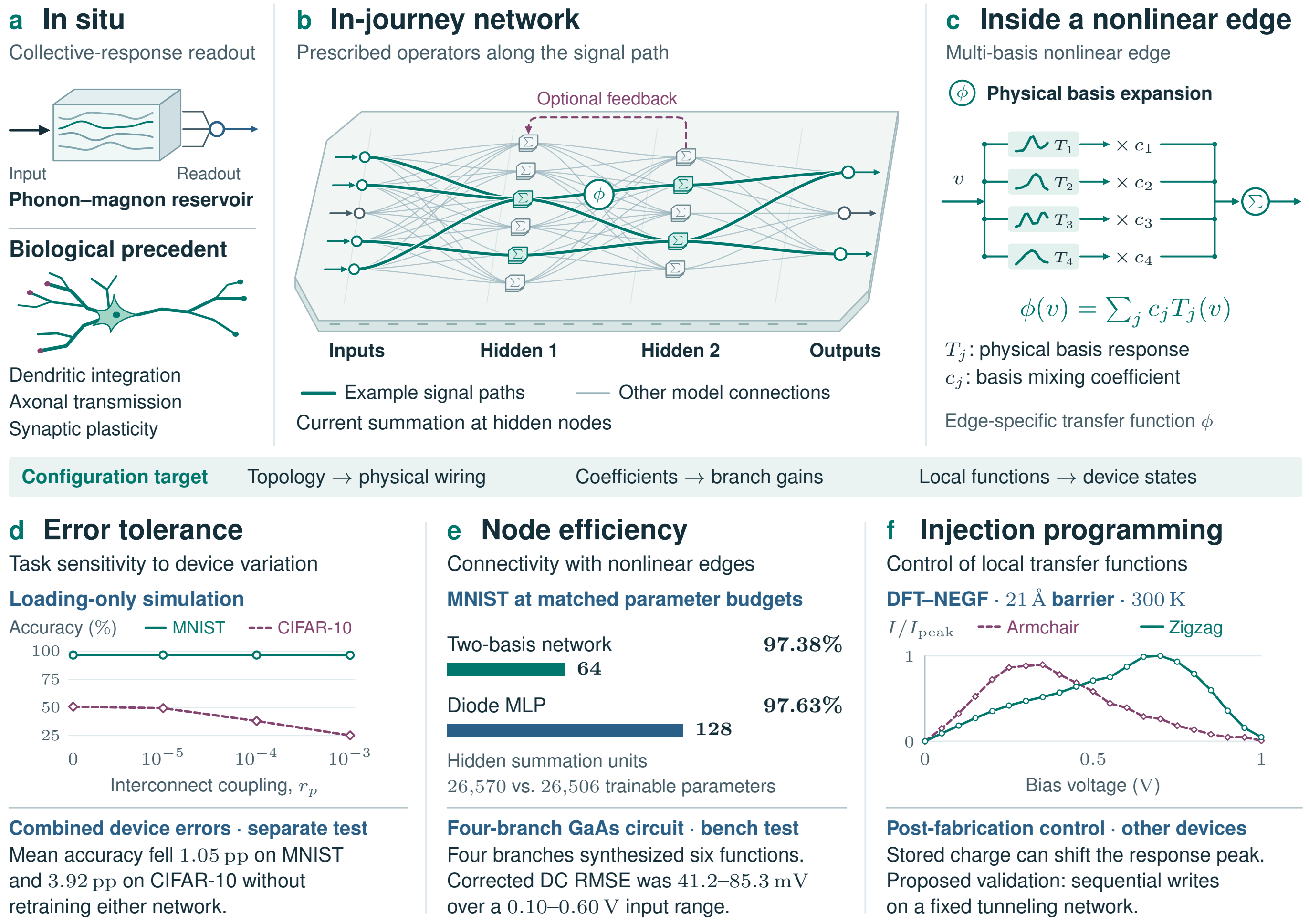}
\caption{Building a neural network into the physical signal path. (a) An in situ system reads out a collective response. (b, c) In the illustrative in-journey network, each node sums currents from incoming edges. The marked edge combines weighted physical basis functions. The dashed path illustrates optional feedback. (d) Interconnect loading and combined device perturbations were tested separately~\cite{kelvin}. (e) Network simulations compare hidden-unit counts~\cite{kanalogue}. A separate four-branch circuit demonstrates function synthesis~\cite{diode}. (f) The curves represent two simulated geometries. Post-fabrication programming has been demonstrated in other devices~\mbox{\cite{pang,lee,wen}}. Normalized data in (f) are redrawn from Fig. 3(e, f) of~\cite{kanalogue} (CC BY 4.0).}
\label{fig:overview}
\end{figure*}

\section{In Situ and In-Journey Computing}

Hardware neural networks can assign individual operations, such as matrix--vector multiplication, to dedicated circuits~\cite{legallo}. Work on physical neural networks uses the evolution of a physical system as a trainable transformation~\cite{wright2022,momeni}. Analogue neuromorphic circuits draw on the dynamics of neurons and synapses to choose how devices integrate and transmit signals~\cite{mead}. These approaches overlap. For inference, a useful distinction is how the physical signal acquires the transformations needed for the task. We use the terms \emph{in situ} and \emph{in-journey} to distinguish two ways of organizing these transformations.

In an in situ system, the input excites a medium whose collective response supplies features for inference. Yaremkevich et al.\ classified drawn symbols from waveforms generated by coupled phonons and magnons~\cite{yaremkevich}. In an in-journey system, identifiable structures implement prescribed operations in sequence. For example, Lin et al.\ trained the spatial patterns of successive diffractive layers, then fabricated those layers to perform optical classification~\cite{lin}.

The same hardware can exhibit both forms of organization at different scales. A reservoir may constitute a single operator within a larger wired network. A crossbar sums currents collectively within an array, while the wiring between arrays and nonlinear stages specifies a network at the next scale~\cite{legallo}. Either inference architecture can in principle use in situ training~\cite{momeni}.

In a pyramidal neuron, inputs activated on one thin dendritic branch can integrate differently from the same inputs distributed across branches~\cite{polsky}. In the analogous in-memory circuit, a local stored state determines each branch response, currents from connected branches sum, and the resulting signal drives the next stage (Fig.~\ref{fig:overview}). Prior work has demonstrated both neuromorphic circuits and cascades of trainable physical transformations~\mbox{\cite{mead,wright2022}}.

For a specified network $F=P_L\circ\cdots\circ P_1$, the in-journey mapping assigns a target input--output relation to each stage $P_l$. The network graph identifies the downstream inputs driven by each stage. Their input impedances and the interconnect parasitics determine the electrical load for characterizing its response. This operator-level correspondence motivates the choice of in-journey computing for model-specific inference. Jaeger et al.\ examine how to describe computation across substrates~\cite{jaeger}. Wright et al.\ consider fixed physical implementations of widely reused foundation models~\mbox{\cite{bommasani,wright2026}}.

The precision, connectivity and programmability requirements depend on what deployment must preserve. We examine inference under static weight variation in pretrained checkpoints and in six KANalogue networks trained for two image-classification tasks~\cite{kanalogue}. For tasks that permit retraining, we compare logical connectivity at matched performance across published benchmarks and networks trained with device-derived basis functions. For fixed wiring, we distinguish updates to a mixing coefficient from changes in the shape of a branch response. Previously reported transport simulations characterize the available cold-metal responses, while measurements on fabricated devices establish which response parameters can be written and retained.

\begin{figure*}[t]
\centering
\includegraphics[width=\linewidth]{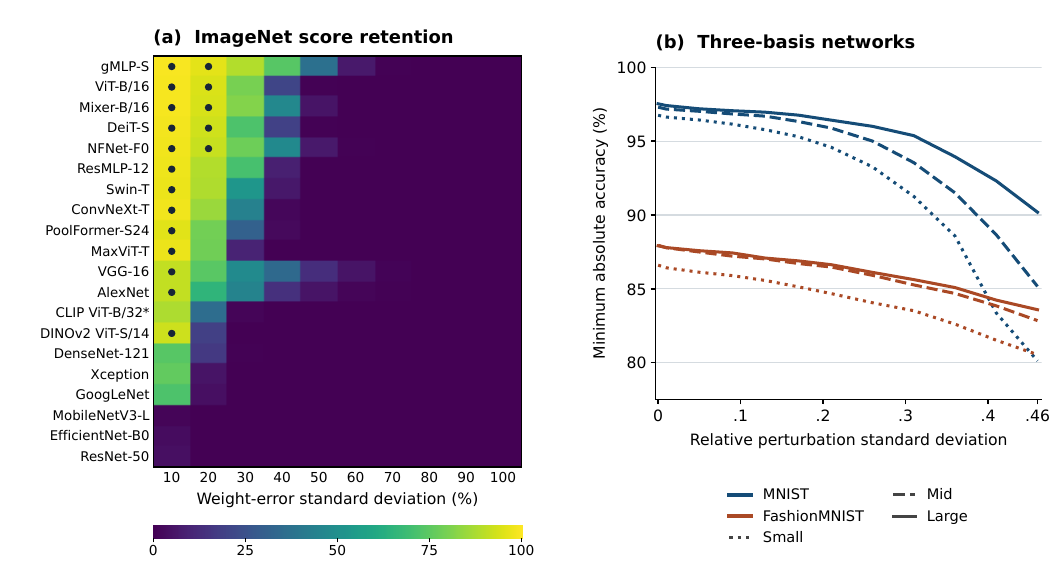}
\caption{Inference under multiplicative noise. (a) Color gives the lowest top-1 accuracy in 100 draws relative to each checkpoint's clean accuracy on the same ImageNet subset. Dots mark retention of at least 90\%. Rows are ordered by retention at 20\% error and include zero-shot CLIP (asterisk). (b) Lowest absolute test accuracy at each Gaussian coefficient-error level, calculated from the archived KANalogue evaluations~\cite{kanalogue}. Dotted, dashed and solid lines denote increasing hidden width within each dataset.}

\label{fig:tol}
\end{figure*}

\section{Error Tolerance of the Physical Signal Path}

\subsection{Pretrained Models under Static Weight Error}

We modeled static fabrication-induced gain errors in the weights of linear and convolutional operators, including supported attention projections. For each draw we applied $\widetilde w_i=w_i(1+\sigma z_i)$ with independent standard normal $z_i$ and relative standard deviation $\sigma$. Shared weight parameter objects were perturbed once per draw. The perturbations were generated in FP32 and held fixed across evaluation samples during FP16 inference. All checkpoints were evaluated without retraining or recalibration.

For each checkpoint and noise level we computed the empirical minimum retention across 100 draws,
\begin{equation}
R_{\min}(\sigma)=\min_{1\le k\le100}
\frac{P(\widetilde W^{(k)}_\sigma)}{P(W)} ,
\end{equation}
where $P(W)$ is the clean score of that checkpoint on exactly the same samples. The score was top-1 accuracy on ImageNet~\cite{imagenet}, binary accuracy on SST-2~\cite{sst}, mean average precision (mAP) on COCO~\cite{coco}, or inverse perplexity on WikiText-2~\cite{wiki}. Manufacturing-yield estimates require measured device-error distributions.

We evaluated 28 checkpoints at ten noise levels ($\sigma=0.10,0.20,\ldots,1.00$) with 100 draws per checkpoint and level, yielding 28,000 evaluations. Table~\ref{tab:cohort} summarizes the counts at 90\% retention. Table~\ref{tab:all} gives every checkpoint's clean subset score and minimum retention at all ten levels.

\begin{table}[t]
\caption{Checkpoints retaining at least 90\% of their clean subset score in all 100 draws. The 20 ImageNet checkpoints include the 19 fixed-head classifiers and zero-shot CLIP. The remaining eight checkpoints cover SST-2, COCO and WikiText-2.}
\label{tab:cohort}\centering\footnotesize
\begin{tabular}{lrrrr}
\hline
 & & \multicolumn{3}{c}{Relative standard deviation}\\
Cohort & $n$ & 10\% & 20\% & 30\%\\
\hline
All tasks & 28 & 16 & 8 & 2\\
ImageNet, fixed classifier heads & 19 & 13 & 5 & 0\\
ImageNet, including zero-shot CLIP & 20 & 13 & 5 & 0\\
SST-2 sentiment & 3 & 3 & 3 & 2\\
COCO detection & 4 & 0 & 0 & 0\\
WikiText-2 language modeling & 1 & 0 & 0 & 0\\
\hline
\end{tabular}
\end{table}

The 19 ImageNet classifiers with task-specific heads used the same 5,000 images (five per class) and checkpoint-specific preprocessing. At 10\% weight error, 13 retained at least 90\% of clean accuracy. Lowering the retention requirement to 70\% admitted 16 at this level, 11 at 20\% error and six at 30\%.

\begin{table*}[t]
\centering\footnotesize
\caption{Inference under static multiplicative weight variation. Clean is the unperturbed score on the evaluation subset, on its native 0--1 scale. Each subsequent entry is the lowest score in 100 draws divided by the clean score, expressed as a percentage. Exact zeros appear as 0 and positive values below 0.005\% as $<0.01$.}
\label{tab:all}
\setlength{\tabcolsep}{3.4pt}
\begin{tabular}{lrrrrrrrrrrr}
\hline
& & \multicolumn{10}{c}{Minimum retention (\%) at relative weight-error standard deviation $\sigma$}\\
Checkpoint & Clean & 10\% & 20\% & 30\% & 40\% & 50\% & 60\% & 70\% & 80\% & 90\% & 100\%\\
\hline
\multicolumn{12}{l}{\itshape ImageNet-1K, top-1 accuracy (5,000 images)}\\
AlexNet & 0.5748 & 90.95 & 65.34 & 44.68 & 13.78 & 5.39 & 1.39 & 0.70 & 0.31 & 0.17 & 0.17\\
ConvNeXt-T & 0.8260 & 97.68 & 84.99 & 44.07 & 1.89 & 0.29 & 0.07 & 0.02 & 0.02 & 0.02 & 0\\
DeiT-S & 0.8046 & 98.41 & 92.94 & 72.09 & 19.34 & 0.65 & 0.10 & 0.02 & 0.02 & 0.02 & 0.02\\
DenseNet-121 & 0.7694 & 74.14 & 16.61 & 0.42 & 0.10 & 0.03 & 0.03 & 0.03 & 0 & 0 & 0.05\\
DINOv2 ViT-S/14 & 0.8268 & 92.31 & 18.84 & 0.07 & 0.02 & 0.02 & 0 & 0.02 & 0.02 & 0 & 0.02\\
EfficientNet-B0 & 0.7880 & 3.27 & 0.08 & 0.03 & 0.03 & 0 & 0.10 & 0.13 & 0.13 & 0.13 & 0.13\\
gMLP-S & 0.8106 & 98.84 & 96.05 & 88.63 & 74.02 & 37.01 & 6.96 & 0.59 & 0.12 & 0.05 & 0.05\\
GoogLeNet & 0.7058 & 71.89 & 4.02 & 0.17 & 0.11 & 0.03 & 0.03 & 0.03 & 0 & 0 & 0\\
MaxViT-T & 0.8462 & 97.02 & 78.42 & 9.97 & 0.33 & 0.05 & 0.02 & 0 & 0 & 0.07 & 0.12\\
Mixer-B/16 & 0.7684 & 98.52 & 94.09 & 81.60 & 46.49 & 5.31 & 0.23 & 0.03 & 0.05 & 0 & 0.03\\
MobileNetV3-L & 0.7660 & 1.36 & 0.10 & 0.03 & 0 & 0 & 0.05 & 0.10 & 0.13 & 0.13 & 0.13\\
NFNet-F0 & 0.8208 & 97.81 & 91.74 & 77.83 & 47.47 & 6.77 & 0.54 & 0.12 & 0.07 & 0.02 & 0\\
PoolFormer-S24 & 0.8108 & 95.58 & 78.69 & 31.03 & 2.44 & 0.22 & 0.12 & 0.02 & 0.02 & 0 & 0.02\\
ResMLP-12 & 0.7708 & 97.28 & 88.38 & 71.04 & 8.82 & 0.16 & 0.03 & 0.05 & 0.13 & 0.13 & 0.13\\
ResNet-50 & 0.8160 & 4.12 & 0.05 & 0.02 & 0.02 & 0 & 0.02 & 0.05 & 0.02 & 0.05 & 0.02\\
Swin-T & 0.8262 & 97.12 & 88.14 & 52.48 & 6.46 & 0.22 & 0.05 & 0 & 0 & 0.02 & 0\\
VGG-16 & 0.7258 & 90.71 & 74.48 & 47.92 & 34.00 & 13.12 & 5.35 & 1.02 & 0.33 & 0.22 & 0.11\\
ViT-B/16 & 0.8474 & 98.80 & 94.26 & 79.32 & 20.77 & 0.42 & 0.07 & 0.02 & 0.02 & 0 & 0.02\\
Xception & 0.8002 & 76.06 & 5.30 & 0.12 & 0.05 & 0 & 0.02 & 0.05 & 0.02 & 0.07 & 0.12\\
CLIP ViT-B/32 & 0.5960 & 87.58 & 35.81 & 1.54 & 0.07 & 0 & 0 & 0.03 & 0.07 & 0 & 0.03\\
\multicolumn{12}{l}{\itshape SST-2, binary accuracy (872 examples)}\\
BERT-base & 0.9243 & 99.01 & 98.39 & 97.15 & 93.18 & 72.95 & 56.82 & 53.23 & 48.01 & 49.88 & 49.50\\
DistilBERT-base & 0.9106 & 98.36 & 97.98 & 97.10 & 94.58 & 89.92 & 68.14 & 56.05 & 54.91 & 48.11 & 49.12\\
RoBERTa-base & 0.9404 & 98.29 & 94.02 & 83.54 & 54.63 & 50.37 & 48.41 & 46.46 & 47.32 & 49.88 & 49.27\\
\multicolumn{12}{l}{\itshape COCO val2017, mAP at IoU thresholds 0.50--0.95 (100 images)}\\
DETR-R50 & 0.4482 & 49.21 & 15.75 & 1.32 & $<0.01$ & 0 & 0 & 0 & 0 & 0 & 0\\
YOLO11n & 0.4315 & 13.01 & 0 & 0 & 0 & 0 & 0 & 0 & 0 & 0 & 0\\
YOLOv8s & 0.4825 & 39.29 & 1.77 & $<0.01$ & 0 & 0 & 0 & 0 & 0 & 0 & 0\\
YOLOv10s & 0.4930 & 38.21 & 1.29 & $<0.01$ & 0 & 0 & 0 & 0 & 0 & 0 & 0\\
\multicolumn{12}{l}{\itshape WikiText-2, inverse perplexity (8,176 scored token transitions)}\\
Qwen2.5-0.5B & 0.0493 & 65.01 & 13.92 & 0.06 & $<0.01$ & $<0.01$ & $<0.01$ & $<0.01$ & $<0.01$ & $<0.01$ & $<0.01$\\
\hline
\end{tabular}
\end{table*}

\subsubsection*{Variation across sizes and architectures}

Figure~\ref{fig:tol}(a) shows how checkpoints on the same task respond as error increases. Across the 19 fixed-head classifiers, the Spearman correlations between the number of perturbed weights and $R_{\min}$ were 0.465, 0.428 and 0.468 at 10\%, 20\% and 30\% weight error. Architecture and training history also varied across these checkpoints. At 30\%, gMLP retained 88.6\% with 19.30 million perturbed weights, while ViT-B/16 retained 79.3\% with 86.29 million. The three MLP-based classifiers (gMLP, Mixer and ResMLP) spanned 71.0--88.6\% retention. Among convolutional models, NFNet-F0 retained 77.8\%, ConvNeXt-T 44.1\%, and ResNet-50 less than 1\%.

Zero-shot CLIP~\cite{clip} received the same images. At every draw we perturbed eligible weights in both towers and their output projections and recomputed the image and text features. Its minimum retention was 35.81\% at 20\% error. The mean of the 20 ImageNet checkpoint minima, including CLIP, was 78.47\%, 55.42\% and 35.15\% at 10\%, 20\% and 30\% error, respectively.

At 30\% error, BERT and DistilBERT each retained over 97\% of clean accuracy on the 872 SST-2 validation examples. The four detectors, evaluated on the same 100 COCO images, had a mean minimum mAP retention of 0.33\%. For Qwen2.5-0.5B we scored 8,176 next-token predictions in disjoint 512-token windows. Its retention, $\mathrm{PPL}_{\rm clean}/\mathrm{PPL}_{\rm perturbed}$, fell from 65.01\% at 10\% error to 0.062\% at 30\%.

\subsection{Coefficient-Error Tolerance in Task-Specific Networks}

We analyzed six KANalogue classifiers trained without weight noise on MNIST and FashionMNIST~\cite{kanalogue}. Each network combines three tunnel-diode basis responses (Z15, Z21 and ZAZ\_21) using learned coefficients. The MNIST models have 32, 64 and 128 hidden units, and the FashionMNIST models have 128, 256 and 512. At inference, Gaussian noise perturbs the mixing coefficients according to Eq.~(6) of~\cite{kanalogue}. The released evaluation code samples noise on each forward pass through a validation batch. By contrast, the pretrained-checkpoint test holds one weight realization fixed across all samples in a draw.

Figure~\ref{fig:tol}(b) shows the minimum recorded accuracy at each of the 12 noise levels in the full Gaussian dataset accompanying~\cite{kanalogue}. The archive contains 40,965--43,874 evaluation records per model per level. At $\sigma=0.31$, minimum accuracy divided by the corresponding clean accuracy ranged from 94.32 to 97.79\% across the six models. At $\sigma=0.46$, minimum absolute accuracies were 80.11, 85.16 and 90.19\% on MNIST and 80.53, 82.84 and 83.58\% on FashionMNIST, in order of increasing width. All six exceeded 90\% retention at $\sigma=0.31$ on their respective tasks. Among the 19 fixed-head ImageNet classifiers, none reached that threshold under static weight variation at $\sigma=0.30$. The two experiments differ in task and noise sampling protocol.

\subsubsection*{Implications for circuit precision}
In KELVIN simulations~\cite{kelvin}, simultaneous device perturbations reduced mean accuracy by 1.05 percentage points on MNIST and 3.92 points on CIFAR-10, from nominal accuracies of 96.81\% and 50.75\%, respectively. A separate interconnect calculation with nominal devices gave 96.82\% and 38.03\% at the same source-model coupling setting, $r_p=10^{-4}$. Translating weight tolerance into a device specification requires the joint distribution of gain and response-shape errors, including spatial correlations and shared drift, under the intended load.

\begin{figure*}[t]
\centering
\includegraphics[width=.90\linewidth]{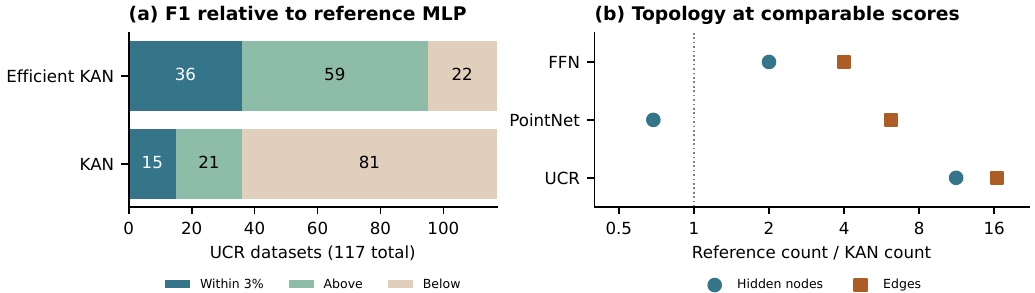}
\caption{Topology across published tasks. (a) Reanalysis of F1 on 117 UCR datasets~\cite{ucr}; above and below denote differences beyond the relative 3\% window. (b) Logical count ratios for Efficient KAN on its 36 matched UCR tasks (median edge ratio), the ModelNet40 classification path excluding T-Net~\cite{point}, and the feed-forward modules of KAT-Small versus DeiT-Base~\cite{kat}. Ratios above one indicate fewer elements in the KAN configuration.}
\label{fig:survey}
\end{figure*}

\section{Node Efficiency through Native Nonlinearity}

\subsection{Cross-Task Analysis of Structural Efficiency}

A fully spatial mapping assigns a physical path to every logical connection. For a model with billions of weights, preserving every original connection makes wiring a first-order design constraint~\cite{wright2026}. Task-level retraining allows the network topology to change subject to a target score. In a Kolmogorov--Arnold network (KAN), each edge computes a learned univariate function and its receiving node sums the incoming values~\cite{kan}. A nonlinear device response can implement part of the edge function locally, potentially reducing the number of summing nodes.

For dense layers of widths $n_0,\ldots,n_L$, we count hidden summing nodes as $H=\sum_{l=1}^{L-1}n_l$ and logical edges as $E=\sum_{l=1}^{L}n_{l-1}n_l$. An edge counts once even if its implementation combines several physical branches. The hardware cost includes all branches used to implement each logical edge.

We compare architectures on the same task using $|P_{\rm KAN}-P_{\rm ref}|/|P_{\rm ref}|\leq 0.03$ for a positive accuracy, F1 or other linear score. This descriptive matching criterion does not establish statistical equivalence or a minimum-size topology. Five benchmark studies cover time series, implicit representations, graph learning, convolutional networks and matched parameter or compute budgets~\mbox{\cite{ucr,inr,graph,conv,fair}}. For the UCR time-series benchmark, the published layer widths determine the logical edge counts, and the task-level F1 scores identify configurations within the matching window. At fixed convolutional depth and width, a change in score can occur without a change in external connectivity. In implicit representations, the best MLP and KAN variants achieve similar intersection-over-union scores for signed-distance fields (0.996 and 0.993), while the MLP leads on image regression (44.74 versus 33.56 dB peak signal-to-noise ratio)~\cite{inr}.

We recalculated Fig.~\ref{fig:survey}(a) from all 117 rows of Appendix Table A1 of Bara\v{s}in et al.~\cite{ucr}, using the tabulated F1 means over five seeds. The selected configurations have hidden widths of $(300,300,300)$ for the MLP, $(40)$ for KAN, and $(40,40)$ for Efficient KAN. Efficient KAN falls within the matching window on 36 datasets, above it on 59 and below it on 22. Among the 36 matched datasets, the hidden-node count falls from 900 to 80 and the median ratio $E_{\rm MLP}/E_{\rm KAN}$ is 16.38. Input length and number of classes vary by dataset and enter both edge counts. The original KAN falls within the window on 15 datasets, above it on 21 and below it on 81.

\begin{table*}[t]
\caption{Widths, parameter counts and reported test accuracies are from KANalogue Appendix Table A1~\cite{kanalogue}. We compute dense logical edges from the widths, with 196, 784 and 3,072 input features for the three tasks and ten outputs in each case. The edge ratio is $E_{\rm RTD\text{-}MLP}/E_{\rm model}$.}
\label{tab:top}\centering\footnotesize
\begin{tabular}{llrrrrr}
\hline
Task & Model & Hidden widths & Parameters & Logical edges & Edge ratio & Accuracy (\%)\\
\hline
MNIST & RTD-MLP & 128 & 26,506 & 26,368 & 1.00 & 97.63\\
 & Two bases & 64 & 26,570 & 13,184 & 2.00 & 97.38\\
 & Three bases & 42 & 26,092 & 8,652 & 3.05 & 96.96\\
FashionMNIST & RTD-MLP & 512, 64 & 435,402 & 434,816 & 1.00 & 88.48\\
 & Two bases & 256 & 407,306 & 203,264 & 2.14 & 88.44\\
 & Three bases & 170 & 405,460 & 134,980 & 3.22 & 88.65\\
CIFAR-10 & RTD-MLP & 2,048, 512 & 7,347,722 & 7,345,152 & 1.00 & 48.93\\
 & Two bases & 1,024, 256 & 6,824,714 & 3,410,432 & 2.15 & 45.31\\
 & Three bases & 682, 256 & 6,819,592 & 2,272,256 & 3.23 & 47.70\\
\hline
\end{tabular}
\end{table*}

For ModelNet40, PointNet and KAN-PointNet achieve 89.2\% and 87.5\% accuracy. The latter uses more main-path hidden nodes (3,072 versus 2,112), yet its main-path edge count falls from 813,248 to 132,096~\cite{point}. KAT-Small attains 81.2\% ImageNet accuracy versus 81.8\% for DeiT-Base, using one quarter as many logical edges in the feed-forward modules across 12 blocks. DeiT-Small also falls within the matching window, so cross-size gains alone cannot isolate the effect of nonlinear edges~\cite{kat}. In offline reinforcement learning, six of nine actor comparisons meet the score window with between one twelfth and one quarter as many hidden actor units. These counts cover only the actor~\cite{rl}.

\begin{figure*}[t]
\centering
\includegraphics[width=.94\linewidth]{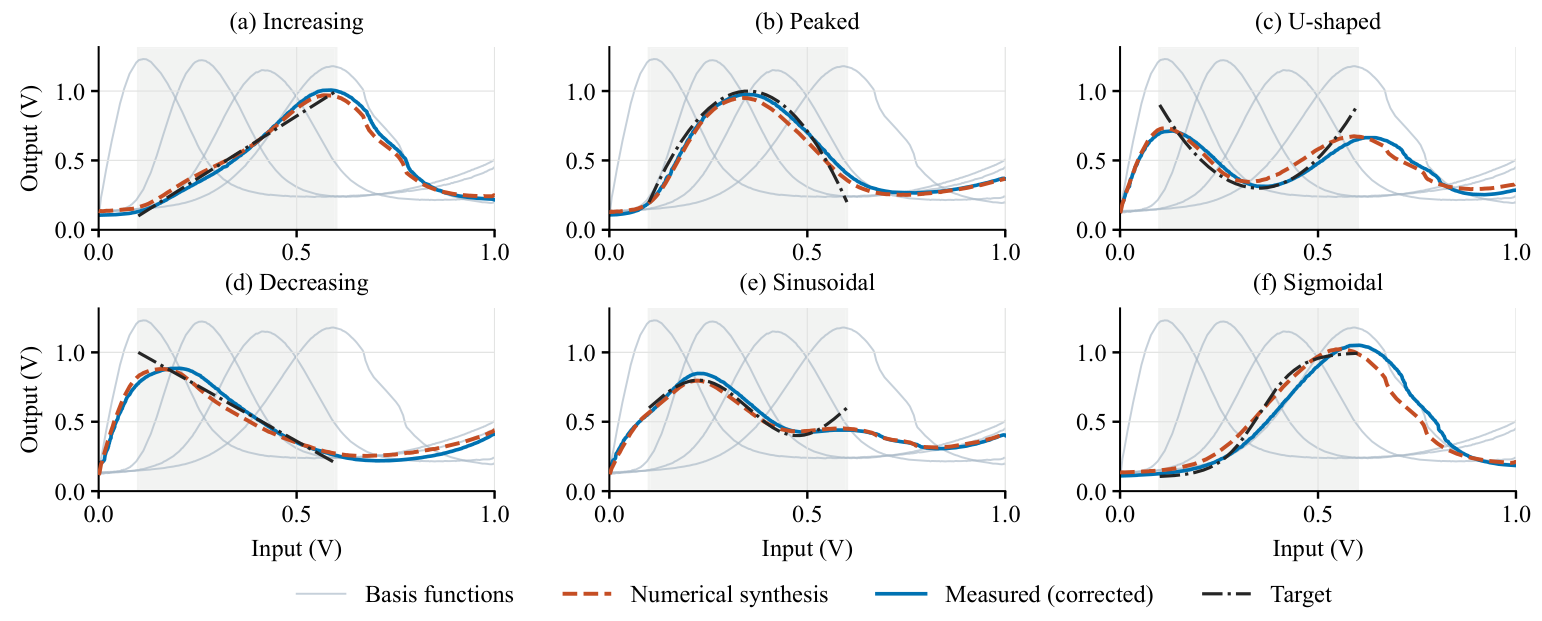}
\caption{Four physical branches synthesize six DC functions. For each target (black dash-dotted), the numerical synthesis (red dashed) and corrected measured output (solid blue) use the same target-specific weights. Pale curves show the branch responses. Shading marks the 0.10--0.60 V fitting interval. Curves reproduced from Fig.~4 of~\cite{diode}.}
\label{fig:dc}
\end{figure*}

\subsection{Topology Reduction with Device-Constrained Basis Functions}

KANalogue restricts the available basis functions to fitted current--voltage responses of tunnel devices~\cite{kanalogue}. From the layer widths in its Appendix Table A1, we counted nodes and edges for every two- and three-basis configuration against the resonant-tunneling-diode MLP on the same task (Table~\ref{tab:top}).

On FashionMNIST the three-basis network uses 170 hidden units versus 576 and attains 88.65\% accuracy versus 88.48\% with 31.0\% of the reference edges. On CIFAR-10 the two-basis model falls outside the score window. The three-basis model is 1.23 percentage points below the reference (2.51\% relative). Both basis count and layer widths change in this comparison. Five of the six device-constrained configurations meet the relative 3\% criterion. The three-basis design qualifies on each task, using 30.9--32.8\% of the corresponding reference edges. These ratios quantify connectivity after task-specific retraining. The depth and width sweeps in Figs.~A6--A7 of~\cite{kanalogue} show diminishing returns to width and task-dependent effects of depth. Input conditioning and layer normalization affect accuracy (Figs.~A9--A10) and contribute to physical implementation cost.

\subsection{Physical Function Synthesis and Hardware Cost}

In a four-branch GaAs tunnel-diode circuit, each branch supplies a nonlinear response with peak adjustment and background compensation. The reported circuit used target-specific weights to combine the measured branch functions for six DC targets~\cite{diode}. On the common 0.10--0.60 V fitting interval, the corrected measurement errors ranged from 41.2 mV RMS for the increasing target to 85.3 mV RMS for the sigmoidal target (Fig.~\ref{fig:dc}). The measurement protocol maps the measured ramp to 0--1 V, applies the same affine correction to the output, adds a common 0.10 V output offset, and smooths each trace with a centered 62--69-sample moving average. The input and output corrections assume a shared channel error. The summation weights were chosen independently of the measured circuit output. Multistage operation also depends on output drive and settling time under load.

The two-basis network uses 64 hidden units in place of 128. Let $a_r$ and $a_s$ be their respective per-unit areas, including dedicated incident branches, and let $A_r$ and $A_s$ include the remaining support and routing area counted once. A reduction in total area requires

\begin{equation}
64a_{r} + A_{r} < 128a_{s} + A_{s}.
\label{eq:area}
\end{equation}

With equal shared area, each richer unit must occupy less than twice the area of a simpler unit for the smaller network to save area. For FashionMNIST, 134,980 three-basis edges entail 404,940 basis contributions if each is implemented separately. This count is 93.1\% of the 434,816 scalar reference edges. Net area savings depend on the area of nonlinear branches, summing circuits and interconnects, as well as the extent of basis sharing. DARWIN illustrates how topology affects hardware cost by learning a sparse pattern of synapses within a dendritic tree~\cite{darwin}. For the tunnel-diode circuit, bias power, output drive and settling time under load are additional design constraints.

\begin{figure}[t]
\centering
\includegraphics[width=\linewidth]{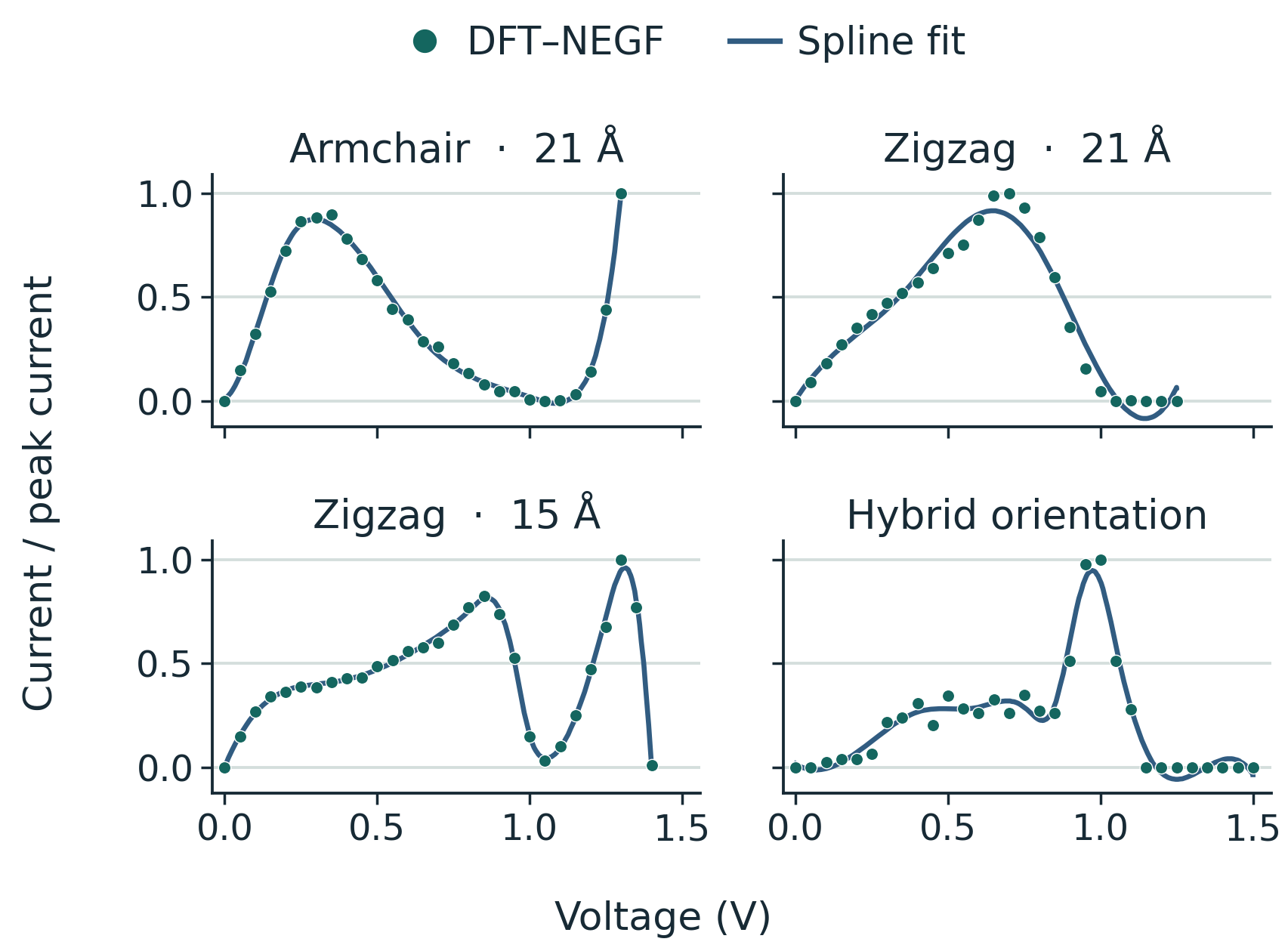}
\caption{Four nonlinear basis responses from DFT--NEGF calculations. Points and spline fits are redrawn from Fig. 3(e)--(h) of~\cite{kanalogue} (CC BY 4.0). Currents are normalized to each geometry's largest calculated value. The four geometries were simulated separately.}
\label{fig:transport}
\end{figure}

\section{Injection Programming of Local Functions}

In a fixed-interconnect architecture, deploying a new model with compatible topology requires writable local parameters. \emph{Injection programming} denotes a physical write process, such as charge storage or ionic redistribution, that sets a computational state retained after removal of the write stimulus.

Let $T(v;s)$ denote the current at input $v$ in retained state $s$. For a scalar weight update of factor $g$, the required response is $T(v;s_1)\simeq gT(v;s_0)$ over the occupied input range, within the model's error allowance. A shift in peak voltage changes the input range over which the branch conducts. Comparing full transfer curves before and after writing separates gain changes from changes in peak position or width.

\subsection{DFT--NEGF Analysis of Cold-Metal Tunnel Devices}

In KANalogue, we used QuantumATK to calculate room-temperature transport through four lateral NbSi$_2$N$_4$/HfSi$_2$N$_4$ cold-metal tunnel structures with density functional theory and nonequilibrium Green's functions (DFT--NEGF)~\cite{kanalogue}. The metallic electrodes flank a semiconductor barrier. Appendix Figs.~A1--A4 of that study specify the atomic structures, and the calculated currents supply the network basis functions.

Armchair and zigzag devices with 21 Å barriers isolate the effect of orientation. Two zigzag devices with 21 and 15 Å barriers isolate the effect of barrier length. A fourth structure combines zigzag and armchair regions. Each calculation yields a different current--voltage curve (Fig.~\ref{fig:transport}).

In the two 21 Å structures, the archived current samples reach their first local maxima at 0.35 V (armchair) and 0.70 V (zigzag)~\cite{kanalogue}. Multiplying the armchair current by a positive constant preserves the voltage of its first local maximum. The 15 Å zigzag configuration exhibits an additional pronounced peak.

In the published network simulations, smooth splines fitted to the calculated currents served as basis functions. An edge with a selected set $S$ of fabricated basis types implements
\begin{equation}
\phi(v)=\sum_{j\in S} c_j T_j(v).
\label{eq:basis}
\end{equation}
Here $T_j$ is the fitted response for geometry $j$, and $c_j$ is its learned mixing coefficient. Writing $c_j$ updates the edge within the span of the selected bases. Programming the basis shape itself requires a retained internal state $s_j$ that changes $T_j(v;s_j)$.

\subsection{Experimental Evidence of Post-Fabrication Programmability}

Merrikh-Bayat et al.\ adapted commercial 180-nm embedded NOR flash technology to build a three-layer classifier containing 101,780 floating-gate cells. With weights set in the fabricated arrays, the prototype achieved 94.7\% on binary-input MNIST~\cite{merrikh}.

Pang et al.\ used pulses on a common graphene floating gate to move the peak of an anti-ambipolar transistor~\cite{pang}. Lee et al.\ used separate floating gates to adjust the center or width of a Gaussian-like transfer curve and measured retention exceeding 10,000 s~\cite{lee}. In both cases the programmed state determines the input range over which a device contributes current.

Wen and colleagues connected a Gaussian-like transistor to a memristor whose conductance is controlled by ion redistribution~\cite{wen}. Write pulses changed the measured peak current while peak position and width varied only slightly. The authors reported a 100-second retention test and characterized the response over 1,000 programming cycles. This amplitude modulation implements a coefficient change with little change in the basis shape.

Ruhtinas and Maasilta wrote weak links into NbTiN with a focused helium beam and varied junction characteristics through local fluence~\cite{beamjj}. Fekri et al.\ found that ion irradiation changed MoS$_2$ transistor transport, with substrate charging contributing to the response~\cite{beamfet}. A one-time exposure can trim the initial operating point. Successive model updates require repeatably accessible states.

Post-fabrication control of a cold-metal basis function remains unverified. Verification requires sequential writes to the same element and measurement of both retained $I(V)$ curves under identical bias and load after a defined retention interval. Their peak amplitudes and normalized profiles distinguish coefficient modulation from a change in basis shape.

\section{Conclusion}

In-journey computing assigns a prescribed input--output relation to each circuit stage. Across the pretrained checkpoints, the measured tolerance to static gain error varied substantially even for classifiers evaluated on the same images. Across the six task-specific three-basis networks, minimum accuracy at 31\% coefficient error exceeded 94\% of the clean baseline. Weight precision can therefore be specified against the accuracy target of the trained network on its intended task. When task-specific retraining is permissible, device-derived nonlinearities can reduce logical connectivity at comparable accuracy. The physical benefit depends on the branch circuitry and wiring required for each nonlinear edge.

On fixed wiring, charge-storage arrays and ionic devices demonstrate retained control of inference weights. The cold-metal calculations identify candidate basis shapes whose post-fabrication writability still requires same-device measurements. For model-specific inference, we favor an in-journey architecture when the design requires each prescribed operation to be mapped to an identifiable circuit stage and characterized under its intended load. At circuit scale, a reduction in edge count can increase the number of independently variable branches per edge. Integrated validation therefore requires measuring task accuracy under interconnect load across successive programmed states of the same circuit.

\end{document}